\documentclass[sigplan,10pt]{acmart}

\renewcommand\footnotetextcopyrightpermission[1]{}
\setcopyright{none}
\acmDOI{}
\acmISBN{}

\newcommand{\LoopSystem}{Loop.xpu}
\newcommand{\LoopLMs}{LoopLMs}
\newcommand{\LoopSSD}{SSD}

\title{Loop.xpu: Efficient Looped Language Model Inference
on Heterogeneous Mobile SoCs}

\author{Hailong Zou}
\authornote{Both authors contributed equally to this research.}
\affiliation{%
  \institution{Peking University}
  \department{School of Computer Science}
  \city{Beijing}
  \country{China}
}

\author{Taohong Han}
\authornotemark[1]
\affiliation{%
  \institution{Tianjin University}
  \department{School of Artificial Intelligence}
  \city{Tianjin}
  \country{China}
}

\author{Maoliang Li}
\affiliation{%
  \institution{Peking University}
  \department{School of Computer Science}
  \city{Beijing}
  \country{China}
}

\author{Yuze Lei}
\affiliation{%
  \institution{Wuhan University}
  \department{School of Computer Science}
  \city{Wuhan}
  \country{China}
}

\author{Jiayu Chen}
\affiliation{%
  \institution{Peking University}
  \department{School of Computer Science}
  \city{Beijing}
  \country{China}
}

\author{Zihao Zheng}
\affiliation{%
  \institution{Peking University}
  \department{School of Computer Science}
  \city{Beijing}
  \country{China}
}

\author{Jiawei Yang}
\affiliation{%
  \institution{Peking University}
  \department{School of Computer Science}
  \city{Beijing}
  \country{China}
}

\author{Xiang Chen}
\authornote{Corresponding author: Xiang Chen,
\texttt{xiang.chen@pku.edu.cn}.}
\affiliation{%
  \institution{Peking University}
  \department{School of Computer Science}
  \city{Beijing}
  \country{China}
}

\newif\ifLoopHasReferences
\LoopHasReferencestrue

\begin{document}
\pagestyle{plain}

\begin{abstract}
Looped language models (\LoopLMs{}) are particularly attractive for memory-constrained smartphones, as they improve reasoning capabilities by increasing computational depth without increasing parameter storage. However, sequential dependencies between loops prolong token generation. Self-speculative decoding (\LoopSSD{}) alleviates this limitation by batching early-loop drafting with later-loop verification. On mobile SoCs, however, the increased execution cost per step can outweigh the benefits of fewer decoding steps. We find that speculative tokens incur non-uniform NPU execution costs, dynamic batch shapes and branches inflate memory consumption, and per-loop key--value (KV) accesses intensify memory bandwidth pressure.
We present \LoopSystem{}, a heterogeneous inference runtime that adapts speculation to hardware costs and verification feedback, shares memory across execution plans and speculative branches, and asynchronously ranks KV blocks on the GPU for early-loop sparse attention. Across three \LoopLMs{}, \LoopSystem{} achieves $1.41\times$--$2.75\times$ lossless decoding speedups over serial NPU execution. Its approximate mode achieves $1.60\times$--$2.02\times$ end-to-end speedups over LOON on LongBench.
\end{abstract}


\maketitle

\section{Introduction}
\label{sec:introduction}
With advances in mobile agents and on-device applications,
the demand for more capable on-device models continues to
grow~\cite{wang2024mobileagentv2,zhao2026mobilellmr2}.
However, the limited memory capacity of mobile devices constrains
capability improvements through parameter
scaling~\cite{xue2024powerinfer2,li2026bigmomo,zou2026mixmomo}.
\textit{Looped Language Models} (\LoopLMs{}) decouple parameter count from
computational depth by iteratively executing a shared stack of Transformer
blocks~\cite{dehghani2019universal,zhu2025scaling}.
Each execution of the shared stack constitutes a loop, with each subsequent
loop strictly depending on the output hidden states of the preceding loop.
By increasing the loop count, \LoopLMs{} improve reasoning capability without
expanding the weight memory footprint~\cite{zhu2025scaling,geiping2025scaling}.
Despite this advantage, strict inter-loop dependencies force
sequential loop execution, prolonging the critical path of token
generation and inflating decoding latency on smartphones~\cite{ha2026wavefront,hao2026dualslot,liu2026loopahead}.

\begin{figure}[t]
  \centering
  \includegraphics[width=\columnwidth]{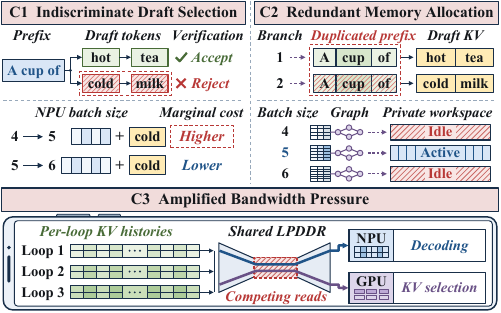}
  \caption{Challenges of cross-loop \LoopSSD{} on mobile SoCs.}
  \label{fig:intro-challenges}
\vspace{-4mm}
\end{figure}

To alleviate this bottleneck, \textit{Self-Speculative Decoding} (\LoopSSD{}) predicts the next token from intermediate hidden states and begins processing it before the current token completes all its loops, shortening the decoding critical path without a separate draft
model~\cite{ha2026wavefront,liu2026loopahead}.
The intermediate results of the predicted token are reused if the final loop confirms the prediction and discarded otherwise.
Since all loops share weights, tokens at different loop depths
can be batched to amortize weight reads.
Such cross-loop batching exposes parallelism across tokens, but batch
size and composition vary with prediction and verification outcomes,
so its latency benefit depends heavily on the underlying hardware.

Modern mobile systems-on-chip (SoCs) integrate heterogeneous
accelerators, including CPUs, GPUs, and neural processing
units (NPUs)~\cite{chen2025characterizing}.
CPUs efficiently handle irregular control flow, GPUs support
flexible data-parallel computation, and NPUs specialize in
dense matrix operations~\cite{hao2026scaling,zou2026mixmomo}.
Under a unified memory architecture (UMA), these units share
a common DRAM pool with limited capacity and
bandwidth~\cite{chen2025characterizing}.
Combining \LoopLMs{} with \LoopSSD{} offers two potential
advantages on mobile SoCs.
\emph{Memory efficiency.} Weight sharing across loops and
the absence of a separate draft model reduce the weight
footprint, making it easier to keep model weights resident
in DRAM and avoid costly transfers from
flash~\cite{xue2024powerinfer2,li2026bigmomo}.
\emph{Compute efficiency.} Cross-loop batching combines
matrix--vector products into a single matrix multiplication,
improving NPU matrix unit
utilization~\cite{hao2026scaling,dong2026loon}.

LOON and LoopTransX accelerate cross-loop \LoopSSD{} on
mobile NPUs through hardware-aware execution and speculative
scheduling~\cite{dong2026loon,park2026looptransx}.
However, the latency benefits of speculation remain
sensitive to draft utility and nonuniform NPU execution
costs.
Moreover, maintaining multiple execution graphs and
speculative key--value (KV) states can increase runtime
memory consumption, while per-loop KV accesses intensify
bandwidth pressure as contexts
grow~\cite{park2026looptransx,huang2026dynamic,chen2025characterizing}.

Additional computation and memory accesses can increase
per-step latency enough to offset the savings from fewer
decoding steps.
As illustrated in Figure~\ref{fig:intro-challenges},
we identify three key challenges arising from the
interaction between cross-loop \LoopSSD{} and the
hardware constraints of mobile SoCs.

\textbf{(1) Indiscriminate Draft Selection.}
Batching more draft tokens increases cross-loop parallelism
and can reduce the number of decoding steps.
However, draft acceptance varies with the generation context,
and rejected drafts waste computation across multiple loops.
Moreover, the marginal cost of processing an additional draft
token on mobile NPUs varies considerably with the batch size.
Fixed speculation policies fail to account for both
variations, potentially increasing the average decoding
latency per token.

\textbf{(2) Redundant Memory Allocation.}
Cross-loop batching requires the runtime to handle dynamically
changing batch shapes and maintain distinct key--value (KV)
states across loops and speculative branches.
Frequent changes in batch shape can trigger costly NPU graph
rebuilds.
Caching graphs for recurring shapes avoids repeated rebuilds,
but allocating a private workspace for each graph wastes
memory since only one graph executes at a time.
Similarly, allocating a separate KV cache for each speculative
branch duplicates storage for their shared prefix.
Such redundancy consumes scarce mobile memory and limits
inference efficiency.

\textbf{(3) Amplified Bandwidth Pressure.}
Although tokens at different loop depths share model weights,
each loop maintains a distinct KV history.
Batching these tokens increases KV traffic per decoding step,
placing growing pressure on DRAM bandwidth as the context
length increases.
Static KV pruning can discard important context and reduce
draft acceptance, whereas dynamically selecting relevant KV
entries incurs additional computation and memory accesses.
Even when offloaded to the GPU, dynamic KV selection can
compete with NPU execution for shared DRAM bandwidth,
undermining the latency benefits of pruning.

\textbf{To address these challenges, we present \LoopSystem{}, a heterogeneous runtime for efficient \LoopLMs{} inference on mobile SoCs.}
\LoopSystem{} coordinates cross-loop \LoopSSD{} across
the CPU, NPU, and GPU through three mechanisms.

\textbf{Latency-Guided Draft Admission.}
To balance speculative progress against execution overhead,
\LoopSystem{} dynamically adjusts cross-loop batch size and
composition based on verification feedback and profiled
NPU latency.
The CPU adapts speculation depth by adjusting the length
of copied token continuations and regulates speculation
breadth by admitting alternative predictions.
When additional tokens incur substantial NPU latency,
the CPU applies stricter admission thresholds to limit
unproductive speculation.

\textbf{Shape-Aware Graph Management.}
To accommodate dynamic batch shapes without repeated
graph reconstruction, \LoopSystem{} maintains a pool
of NPU execution graphs indexed by tensor shapes and
KV access patterns.
Because these graphs execute sequentially, \LoopSystem{}
allows them to share a physical workspace,
avoiding redundant buffer allocation.
Furthermore, \LoopSystem{} maps transient speculative
states into reserved slots within an existing KV bank
and restricts prefill attention to the KV region of the
current loop.

\textbf{Bandwidth-Paced KV Pruning.}
To reduce long-context KV traffic, \LoopSystem{} performs
block-level KV pruning in its approximate mode.
The GPU asynchronously summarizes historical KV blocks
and scores their relevance using recent keys as a query
proxy.
The resulting masks allow the NPU to skip less relevant
blocks in early loops while retaining full-context
attention in deeper verification loops.
Layer sampling and periodic score updates limit GPU
memory traffic and mitigate bandwidth contention with
NPU execution.

\begin{figure*}[t]
  \centering
  \includegraphics[width=\textwidth]{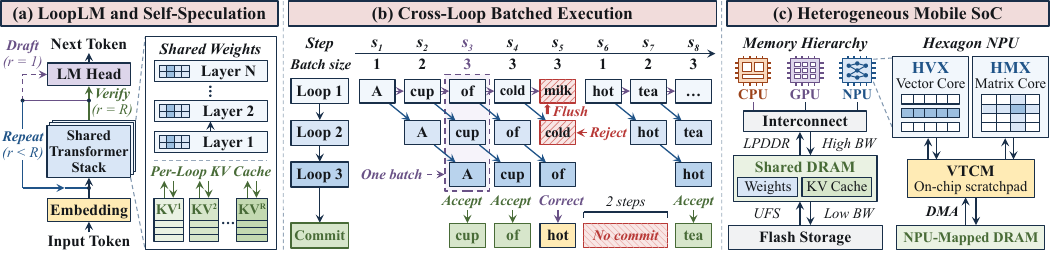}
  \caption{Background on \LoopLMs{} and cross-loop \LoopSSD{}
  on mobile SoCs.}
  \label{fig:background}
\end{figure*}

\textbf{Implementation and evaluation.}
We implement \LoopSystem{} atop \texttt{llama.cpp}
without modifying the model weights or proprietary DSP kernels.
We evaluate it on Ouro-1.4B, OrbitLM-1.8B-Thinking, and
Ouro-2.6B across four benchmarks on two generations of
Snapdragon smartphones.
On Snapdragon 8 Elite Gen~5, the lossless mode achieves
$1.41\times$--$2.64\times$ decoding speedups over serial
NPU execution and $1.30\times$--$1.94\times$ over LOON
on short- and medium-context benchmarks.
On LongBench, bank-local prefill achieves
$1.93\times$--$2.14\times$ TTFT speedups over LOON, while
the approximate mode achieves $1.60\times$--$2.02\times$
end-to-end speedups.
In a LongBench evaluation with a $3{,}584$-token context
setting, \LoopSystem{} reduces runtime ION memory by
$532$--$1{,}219$\,MiB relative to LOON and, in approximate
mode, improves F1 over blind local pruning on Ouro-1.4B
and OrbitLM-1.8B.

Our contributions are summarized as follows.

\begin{itemize}
    \item We characterize cross-loop \LoopSSD{} on mobile SoCs and identify three key challenges involving indiscriminate draft selection, redundant runtime memory allocation, and amplified long-context bandwidth pressure.

    \item We design and implement \LoopSystem{}, a heterogeneous mobile runtime for cross-loop \LoopSSD{} that combines latency-guided draft admission, shape-aware graph management, and bandwidth-paced KV pruning.

    \item We evaluate \LoopSystem{} across three \LoopLMs{}, four benchmarks, and two Snapdragon smartphone generations. We demonstrate up to $2.75\times$ lossless decoding speedup over serial NPU execution and up to $2.02\times$ end-to-end speedup over LOON in approximate mode.
\end{itemize}

\section{Background}
\label{sec:background}

\subsection{Looped Language Models}

\paragraph{Weight-Shared Architecture.}
\LoopLMs{} increase computational depth by repeatedly
executing a shared stack of Transformer
blocks~\cite{dehghani2019universal,zhu2025scaling}.
For the full-stack models considered in this paper, a stack
of $L$ blocks is executed for a fixed number of $R$ loops.
Let $h_t^{(r)}$ denote the hidden state of the token at
position $t$ after loop $r$, where $h_t^{(0)}$ is its
input embedding.
For serial decoding, let $\mathcal{C}_{<t}^{(r)}$ denote
the cached key--value (KV) states of preceding tokens across
all $L$ layers in loop $r$.
The recurrent computation can be written as
\begin{equation}
\label{eq:looplm-recurrence}
\left(h_t^{(r)}, \mathcal{C}_{\leq t}^{(r)}\right)
=
F_{\theta}\left(h_t^{(r-1)}, \mathcal{C}_{<t}^{(r)}\right),
\qquad 1 \leq r \leq R,
\end{equation}
where $F_{\theta}$ executes the shared stack with causal
attention, generates KV entries for the current token, and
updates the cache for loop $r$.
This process performs $RL$ logical block computations
while storing only $L$ physical blocks.
Increasing the loop count therefore extends computational
depth without increasing the parameter count of the shared
stack.

\paragraph{Recurrent Inference and KV Caching.}
Although the loops share model weights, they process
different intermediate hidden states and generally produce
different KV entries.
The runtime therefore maintains logically separate KV
histories for each loop and layer in the execution
considered here.
For a fixed context length and per-loop cache layout,
the total KV storage grows linearly with the number of loops.

During prefill, the runtime can batch the known prompt
tokens and populate the KV histories for all loops.
During serial decoding, the current token must complete
all $R$ sequential loops before its final hidden state is
projected to obtain the next-token logits.
The selected token then becomes the input to the next
decoding step.
For models that support intermediate readouts, an early-loop
hidden state can be projected to predict the next token
before the current token completes all its loops.
These tentative predictions provide the basis for
self-speculative decoding~\cite{zhu2025scaling}.

\subsection{Self-Speculative Decoding in LoopLMs}

\paragraph{Drafting and Verification.}
Conventional speculative decoding commonly uses a separate
draft model to propose tokens for parallel verification by
a target model~\cite{leviathan2023speculative}.
In the \LoopSSD{} setting considered here, \LoopLMs{} use
their intermediate-loop hidden states to generate draft
predictions without storing a separate draft model.
Given $h_t^{(r)}$ with $r<R$, the model applies the output
head to predict a candidate token for position $t+1$.
The runtime can begin computing this candidate before
the token at position $t$ completes all $R$ loops.

Once token $t$ reaches the final loop under the verified
prefix, its final prediction verifies the candidate.
Under greedy decoding, a match allows the candidate's
previously computed hidden and KV states to be retained.
On a mismatch, the runtime discards the invalid candidate
and its dependent speculative states, then continues from
the full-depth prediction.
This procedure preserves the serial greedy output when
the retained states are consistent with the verified prefix
and all loops use the same computations and attention context
as the serial reference, subject to numerical differences.

\paragraph{Cross-Loop Batching.}
Because all loops share weights, tokens at different loop
depths can execute the shared stack in the same batch.
For example, after loop~1 at position $t$ predicts a
candidate for position $t+1$, the next stack invocation
can execute loop~2 for token $t$ and loop~1 for the
candidate at $t+1$.
The batch shares projection weights across its rows, while
attention uses the appropriate causal mask and KV states
for each row's loop and speculative
path~\cite{dong2026loon,park2026looptransx}.
By allowing drafting and verification to proceed together,
cross-loop batching can amortize weight reads across tokens
and reduce the number of sequential stack invocations.

Speculative batches can be expanded along two dimensions.
Speculation depth refers to the number of consecutive draft
tokens along a candidate path, whereas speculation breadth
refers to the number of alternative branches at a given
position.
For example, observed continuations can extend a path when
a context suffix recurs, while alternative predictions can
create parallel branches~\cite{dong2026loon,park2026looptransx}.
As candidates are added, accepted, or rejected, batch size
and composition change across decoding steps.
The runtime must therefore track valid KV states
for each loop and speculative path.

\subsection{Heterogeneous Mobile SoCs}

\begin{figure}[t]
  \centering
  \includegraphics[width=\columnwidth]{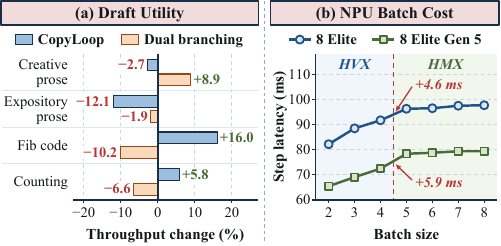}
  \caption{Draft utility and NPU batch cost.}
  \label{fig:motiv-cost}
\vspace{-5mm}
\end{figure}

\paragraph{Heterogeneous Processing Units.}
Mobile SoCs integrate CPUs, GPUs, and NPUs with different
execution characteristics~\cite{chen2025characterizing}.
CPUs support low-latency control flow, enabling management
of speculative batches and branches.
GPUs such as Adreno provide flexible data parallelism for
independent operations, including KV block processing.
On Snapdragon SoCs, the Hexagon NPU combines HVX vector
units for vector operations with HMX matrix units for tiled
matrix multiplication~\cite{hao2026scaling}.
Cross-loop batches can exploit HMX for shared-weight
projections, but execution cost varies with batch size and
the active loops~\cite{dong2026loon}.
NPU execution plans and buffer bindings are often
shape-specific, so changes in batch shapes or KV views can
require graph reconstruction~\cite{huang2026dynamic}.

\paragraph{Unified Memory Architecture.}
Under a unified memory architecture (UMA), CPUs, GPUs, and
NPUs share limited DRAM capacity and
bandwidth~\cite{chen2025characterizing}.
Model weights, loop-specific KV histories, speculative
states, and execution buffers compete for this capacity.
Compatible memory mappings allow processors to access
shared KV states without explicit copies, although
synchronization may still be needed.
Meanwhile, concurrent GPU and NPU accesses can compete for
DRAM bandwidth, especially as the context grows.
\section{Characterization and Motivation}
\label{sec:motivation}

\begin{figure}[t]
  \centering
  \includegraphics[width=\columnwidth]{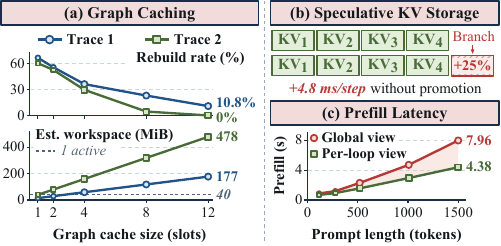}
  \caption{Graph caching and KV management overheads.}
  \label{fig:motiv-memory}
\vspace{-4mm}
\end{figure}

To understand the challenges of cross-loop \LoopSSD{} on
mobile SoCs, we characterize its execution on Snapdragon
smartphones.
We examine how draft acceptance and NPU batch costs affect
decoding latency, how graph and KV state management affect
runtime memory consumption, and how per-loop KV accesses
and concurrent GPU traffic contribute to DRAM bandwidth
contention in long-context inference.
These observations motivate the design of \LoopSystem{}.

\subsection{Excessive Self-Speculation Overhead}
\label{sec:cost}

\paragraph{Workload-Dependent Draft Utility.}
On Snapdragon 8 Elite Gen~5, we apply two fixed strategies
to a cross-loop \LoopSSD{}
baseline~\cite{ha2026wavefront}.
CopyLoop~\cite{du2026copyloop} extends speculation depth
using observed continuations, while dual branching increases
breadth with an alternative candidate.
Figure~\ref{fig:motiv-cost}(a) shows that CopyLoop improves
throughput on code and counting workloads but degrades it
on prose.
Dual branching improves throughput on creative prose but
degrades it on the other workloads.
A copied continuation helps only while its tokens match
the final predictions; a mismatch invalidates dependent
drafts.
An alternative branch can be reused only when the primary
candidate is rejected and the alternative matches the final
prediction.
Draft utility therefore varies with generation context,
making fixed strategies prone to redundant computation
and inconsistent latency benefits.

\paragraph{Batch-Dependent NPU Cost.}
For Ouro-2.6B, we measure NPU step latency across batch
sizes on two Snapdragon platforms.
Figure~\ref{fig:motiv-cost}(b) shows that latency increases
as the batch grows in the HVX regime, rises at the
transition to HMX, and levels off.
HVX uses vector operations for small batches, whereas
HMX tiles can accommodate additional rows without
proportionally increasing matrix execution time.
A latency breakdown on Snapdragon 8 Elite Gen~5
shows that attention over loop-specific KV histories
contributes substantially to the increase at this transition.
These nonuniform costs make it difficult for fixed
speculation strategies to balance draft utility against
execution overhead.

\subsection{Inflated Runtime Memory Footprint}
\label{sec:memory}

\paragraph{Redundant Graph Workspaces.}
Cross-loop batches change frequently in size and active
loop count, potentially requiring different NPU execution
graphs.
On Snapdragon 8 Elite Gen~5, traces from Ouro-2.6B and
OrbitLM-1.8B on a math workload show a limited set of
recurring combinations.
Figure~\ref{fig:motiv-memory}(a) shows that larger graph
caches reduce rebuilds, but reserving private workspaces
for every cached graph increases the estimated workspace
footprint.
With sequential graph execution, temporary workspaces are
not needed simultaneously, making separate reservations
redundant.

\paragraph{Redundant Speculative KV Storage.}
Speculative branches share the KV history of their committed
prefix at each loop.
However, allocating a full KV bank for an alternative
branch reserves separate capacity for that shared history,
although only states after the branch point require separate
storage.
As Figure~\ref{fig:motiv-memory}(b) illustrates, the
additional bank increases KV capacity.
In our measurement, it also increases decode latency even
when no alternative branch is promoted.

\paragraph{Redundant KV Scans During Prefill.}
During prefill, each loop attends only to its own KV
history, but a global KV view can cause attention kernels
to scan masked entries from earlier loops.
Figure~\ref{fig:motiv-memory}(c) shows that restricting
the view to the current loop reduces prefill latency, with
the gap widening as the prompt grows.
KV organization therefore affects both memory consumption
and prefill efficiency.

\subsection{Amplified Bandwidth Pressure}
\label{sec:bandwidth}

\begin{figure}[t]
  \centering
  \includegraphics[width=\columnwidth]{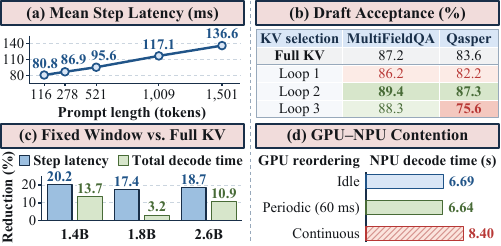}
  \caption{KV pruning and GPU--NPU contention.}
  \label{fig:motiv-kv}
\vspace{-4mm}
\end{figure}

\paragraph{Escalating KV Accesses.}
Although tokens at different loop depths share model
weights, each loop maintains a distinct KV history.
As the context grows, full-context attention accesses more
KV states for each active loop.
Figure~\ref{fig:motiv-kv}(a) shows that the mean
decoding-step latency of Ouro-2.6B increases with prompt
length.
These per-loop KV accesses can place growing pressure on
shared DRAM bandwidth.

\paragraph{Loop-Dependent Pruning Effects.}
We apply KV selection to one intermediate loop at a time
on Ouro-1.4B under a fixed block budget.
Figure~\ref{fig:motiv-kv}(b) shows that its effect on draft
acceptance varies with loop depth and workload.
This suggests that the importance of historical KV states
can differ across loop depths and contexts, complicating
KV selection.

\paragraph{Limited Benefits of Static Pruning.}
We apply a fixed local KV window in early loops on a
retrieval task.
Figure~\ref{fig:motiv-kv}(c) shows that, compared with
full KV, the window reduces per-step latency across models
but yields a smaller relative reduction in total decoding
time.
The window can discard relevant mid-context information,
increasing verification rejections and adding decoding
steps that offset part of the per-step savings.
Such pruning can affect output accuracy.

\paragraph{GPU--NPU Bandwidth Contention.}
We run GPU KV reordering concurrently with NPU decoding
on Snapdragon 8 Elite.
Figure~\ref{fig:motiv-kv}(d) shows that continuous
reordering increases decoding time, whereas periodic
reordering at the tested interval keeps it close to the
GPU-idle baseline.
Because the GPU and NPU share DRAM bandwidth, frequent GPU
accesses can delay NPU execution.
This contention can offset the benefits of GPU-offloaded
KV processing.

\subsection{Heterogeneous Execution Opportunities}
\label{sec:opportunities}

\begin{figure}[t]
  \centering
  \includegraphics[width=\columnwidth]{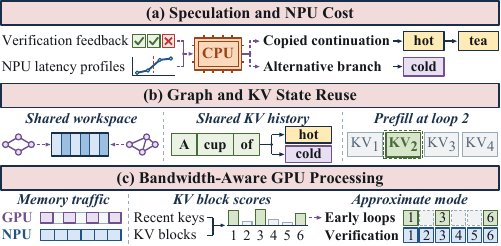}
  \caption{Heterogeneous execution opportunities.}
  \label{fig:opportunities}
\vspace{-4mm}
\end{figure}

\begin{figure*}[t]
  \centering
  \includegraphics[width=\textwidth]{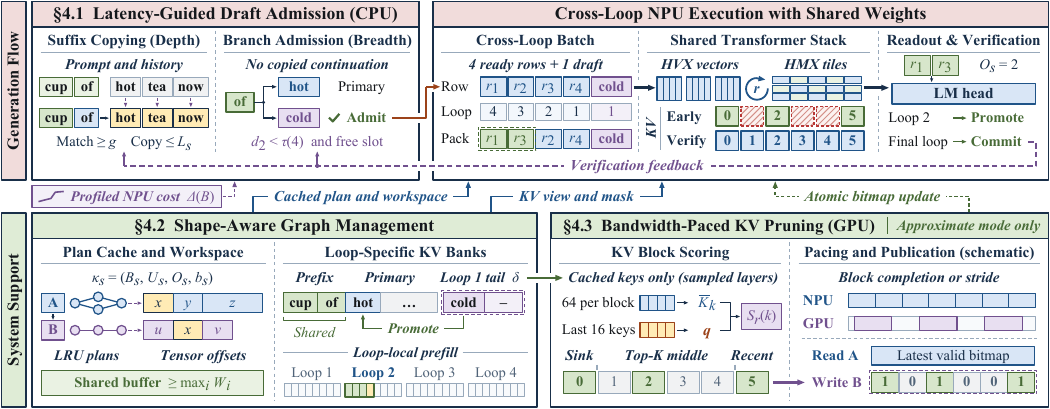}
  \caption{Architecture of \LoopSystem{} on heterogeneous mobile SoCs.}
  \label{fig:design-overview}
\vspace{-4mm}
\end{figure*}

As illustrated in Figure~\ref{fig:opportunities}, these
observations reveal three opportunities for efficient
cross-loop \LoopSSD{} on mobile SoCs.

\paragraph{Speculation and NPU Cost.}
Draft utility varies with generation context, while the
marginal NPU cost of additional draft tokens depends on
the batch size.
Verification feedback provides an online signal of draft
utility, and NPU latency profiles estimate the cost of
expanding the batch.
Together, these signals can guide the CPU in adjusting the
length of copied continuations and admitting alternative
branches, balancing speculative progress against execution
overhead.

\paragraph{Graph and KV State Reuse.}
Although batch shapes change frequently, recurring shapes
enable NPU graph caching, while sequential execution
allows the graphs to share temporary workspaces.
At each loop depth, speculative branches share their
committed KV history, requiring separate storage only for
states after the branch point.
During prefill, attention needs only the current loop's KV
region, so masked entries in other loops need not be scanned.

\paragraph{Bandwidth-Aware GPU Processing.}
The usefulness of historical KV states varies across loop
depths and contexts, so a fixed local window may discard
information needed for accurate speculation.
In approximate mode, the GPU can asynchronously summarize
and score historical KV blocks using recent keys as a query
proxy, without waiting for intermediate NPU activations.
This creates an opportunity to prune less relevant blocks
in early loops while retaining full-context attention in
deeper verification loops.
The GPU reordering experiment further suggests that
controlling GPU memory traffic can limit contention with
NPU execution.
\section{System Design}
\label{sec:design}

Figure~\ref{fig:design-overview} illustrates how
\LoopSystem{} coordinates the CPU, NPU, and GPU for
cross-loop \LoopSSD{} on mobile SoCs.

At each decoding step, the CPU uses \textit{Latency-Guided
Draft Admission} in Section~\ref{sec:admission} to form a
batch, adjusting speculation depth and breadth using
verification feedback and profiled NPU latency.
The NPU executes the batch using a shape-specific graph.
\textit{Shape-Aware Graph Management} in
Section~\ref{sec:workspace} caches recurring graphs that
share a temporary workspace.
It stores transient speculative states in reserved
slots of an existing KV bank.
When final-loop predictions are available, the CPU uses
them to verify drafts and update the committed prefix.
During prefill, loop-local KV views avoid scanning masked
entries from other loops.
In approximate mode, \textit{Bandwidth-Paced KV Pruning}
in Section~\ref{sec:gpu} uses the GPU to asynchronously
summarize historical KV blocks and score them using recent
keys as a query proxy.
The resulting masks allow early-loop attention to skip
less relevant blocks while deeper verification loops retain
full-context attention.
Layer sampling and periodic updates limit GPU memory traffic and mitigate contention with NPU execution.

\subsection{Latency-Guided Draft Admission}
\label{sec:admission}

\begin{figure}[t]
  \centering
  \includegraphics[width=\columnwidth]{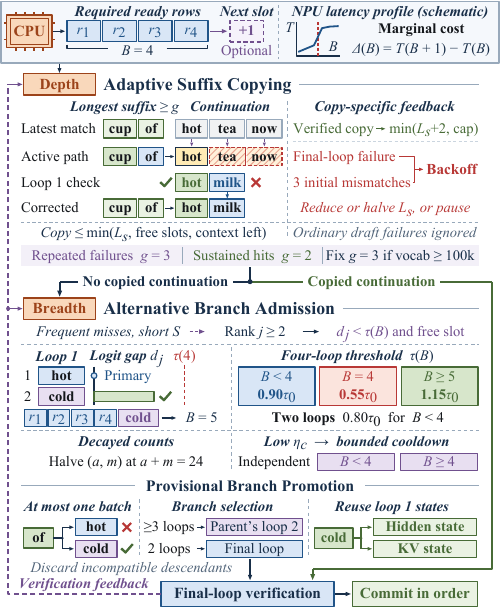}
  \caption{Latency-guided draft admission.}
  \label{fig:design-admission}
\vspace{-4mm}
\end{figure}

Section~\ref{sec:cost} shows that draft utility varies
with context, while the NPU cost of additional drafts
depends on batch size.
As Figure~\ref{fig:design-admission} shows, \LoopSystem{}
uses verification feedback and profiled NPU latency to
regulate speculation depth and breadth.

\paragraph{Batch Latency and Admission.}
At each decoding step, the CPU reserves batch slots for
required ready rows before considering optional drafts.
For a batch of $B$ rows, let $T(B)$ denote the profiled NPU
latency of the shared stack.
The marginal cost of adding a row is
$\Delta(B)=T(B+1)-T(B)$.
The CPU uses verification feedback and the profiled cost
regimes to regulate draft admission.
Because runtime latency also depends on loop composition
and KV context, the profile serves as a batch-size cost
estimate for scheduling.

\paragraph{Adaptive Suffix Copying.}
To extend speculation depth, the CPU appends the loop~1
prediction to the active path.
It then searches the prompt, committed output, and
provisional path for the latest earlier occurrence of the
longest matching suffix~\cite{du2026copyloop}.
If the match meets the minimum length $g$, the CPU copies
the following tokens up to the copy budget $L_s$, the
remaining batch capacity, or the maximum context length.

A loop~1 check compares each newly computed prediction with
its copied successor.
A mismatch truncates the dependent continuation and starts
a corrected speculative path.
Copied tokens still require final-loop verification before
commitment.
The controller adjusts $g$ and $L_s$ using copy-specific
feedback.
The default $g$ is two tokens; it increases to three after
repeated copy failures and returns to two after sustained
copy hits.
For models with at least 100,000 vocabulary entries, $g$
remains at three.
A verified copy increases $L_s$ by two up to its cap.
A final-verification failure triggers immediate backoff,
whereas an initial mismatch at the loop~1 check must recur
three times before backoff.
Based on recent copy productivity, it reduces or halves
$L_s$, or temporarily suspends copying.
Ordinary draft failures do not penalize copying.

\paragraph{Alternative Branch Admission.}
When loop~1 produces a primary prediction without a copied
continuation, the CPU may consider alternatives at the
same position.
To detect uncertainty, the controller tracks decayed
acceptance and miss counts $(a,m)$ and a clean-acceptance
streak $S$.
The counts are halved when $a+m$ reaches 24, giving greater
weight to recent feedback.
Branching is favored when recent misses are frequent and
the clean-acceptance streak is short.

The CPU examines lower-ranked loop~1 predictions in order.
Let $z_{t,(j)}^{(1)}$ denote the $j$-th largest logit at
position $t$.
The candidate at rank $j\geq2$ has a logit gap
$d_j=z_{t,(1)}^{(1)}-z_{t,(j)}^{(1)}$ from the primary
prediction.
It is admitted if $d_j<\tau(B)$ and a slot is available,
where $B$ is the batch size before admission.

For four-loop models, the batch-dependent threshold is
\begin{equation}
\label{eq:branch-threshold}
\tau(B)=\tau_0
\begin{cases}
0.90 & B<4,\\
0.55 & B=4,\\
1.15 & B\geq5,
\end{cases}
\end{equation}
where $\tau_0$ is the base logit-gap threshold.
The threshold is strictest at $B=4$ and relaxes after the
profiled cost boundary.
For two-loop models, $\tau(B)=0.80\tau_0$ when $B<4$.

The controller also tracks promotion rates $\eta_c$
separately for $B<4$ and $B\geq4$.
When branching is unproductive in one regime, admission
in that regime enters a bounded cooldown before its
counters are reset.
This keeps low returns in one batch regime from disabling
branching in the other.

\paragraph{Provisional Branch Promotion.}
Each alternative remains active for at most one batch.
For models with at least three loops, the parent's loop~2
prediction selects the branch; for two-loop models,
selection occurs at final verification.
If an alternative matches the selected token, \LoopSystem{}
reuses its loop~1 hidden and KV states and discards
incompatible descendants.
Otherwise, execution continues from the selected prefix.
Intermediate promotions remain provisional, and tokens
are committed in order only after final-loop verification.

\subsection{Shape-Aware Graph Management}
\label{sec:workspace}

\begin{figure}[t]
  \centering
  \includegraphics[width=\columnwidth]{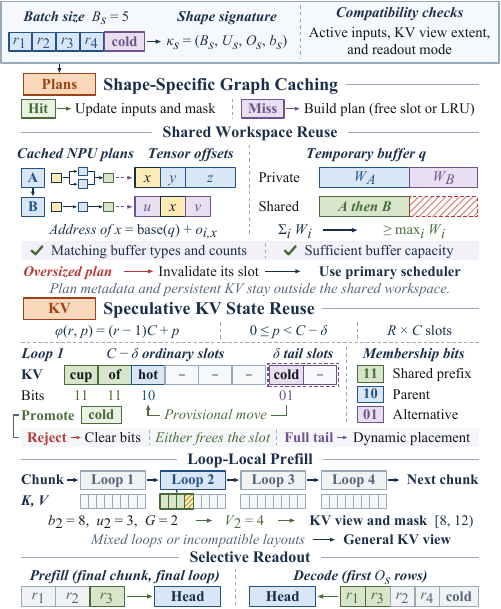}
  \caption{Shape-aware graph and KV management.}
  \label{fig:design-workspace}
\vspace{-4mm}
\end{figure}

As shown in Section~\ref{sec:memory}, dynamic batch shapes
and speculative branches can cause repeated NPU graph
reconstruction and redundant memory allocation.
Figure~\ref{fig:design-workspace} illustrates how
\LoopSystem{} caches execution graphs, allows them to share
a temporary workspace, and manages speculative KV states
and prefill views within loop-specific KV banks.

\paragraph{Shape-Specific Graph Caching.}
An NPU execution plan records the operator graph, backend
assignments, and temporary tensor offsets.
For decoding step $s$, the runtime uses the shape signature
$\kappa_s=(B_s,U_s,O_s,b_s)$, where $B_s$ is the batch
size, $U_s$ counts distinct logical sequences, $O_s$ is the
number of rows requiring vocabulary projection, and $b_s$
is the KV view base offset.
The runtime also checks the active graph inputs, KV view
extent, and readout mode to determine whether a cached plan
is compatible.
On a cache hit, it updates the input tensors and attention
mask; on a miss, it constructs a plan in a free slot or
replaces the least recently used plan.

\paragraph{Shared Workspace Reuse.}
Each cached plan retains its own graph scheduler and tensor
offset layout, while compatible plans borrow the primary
scheduler's physical buffers.
For tensor $x$ assigned to buffer $q$ by plan $i$, its
address is $\operatorname{base}(q)+o_{i,x}$, where
$o_{i,x}$ respects backend alignment and within-graph tensor
lifetime constraints.
Because cached graphs execute sequentially, their temporary
tensors can reuse the same buffers after each execution
finishes.

For a given compatible buffer, let $W_i$ denote the capacity
required by plan $i$.
Private allocation reserves $\sum_i W_i$, whereas a shared
buffer needs capacity of at least $\max_i W_i$.
Persistent KV states and plan metadata remain outside the
shared temporary workspace.
Sharing applies when buffer types and counts match and the
existing workspace has sufficient capacity.
If a new plan exceeds that capacity, the runtime invalidates
the slot and falls back to the primary scheduler without
disturbing other cached plans.

\paragraph{Speculative KV State Reuse.}
The runtime divides KV storage into $R$ banks of $C$ slots,
with one bank per loop.
When branching is enabled, it reserves a tail of $\delta$
slots in the first bank for temporary alternative-branch
states.
For one-based loop index $r$ and zero-based token position
$p$, ordinary KV entries map to
\begin{equation}
\label{eq:loop-kv-mapping}
\phi(r,p)=(r-1)C+p,\qquad 0\leq p<C-\delta.
\end{equation}
This gives all loops the same $C-\delta$-slot context limit.

Using sequence membership bits, an alternative branch shares
its parent's valid KV history through the branch point,
including the committed prefix.
Its loop~1 KV state after the branch point occupies a free
tail slot.
Upon rejection, the runtime clears its transient membership
and releases the slot.
Upon promotion, it relocates the selected entry to its
ordinary slot and releases the tail slot.
The promotion remains provisional until final-loop
verification.
The reserved-tail layout uses the existing $RC$ KV slots
without a dedicated branch bank.
If the tail is full, the runtime falls back to dynamic
placement for the alternative state.

\paragraph{Loop-Local Prefill and Selective Readout.}
\LoopSystem{} processes each prompt chunk through all $R$
loops before advancing to the next chunk.
For a prefill batch confined to loop $r$ and its KV bank,
the runtime sets the K and V view base to $b_r=(r-1)C$.
Let $u_r$ be the exclusive upper bound, relative to $b_r$,
of KV positions needed through the attention view,
and let $G$ be the padding granularity.
The active view is
\begin{equation}
\label{eq:prefill-kv-view}
\begin{aligned}
V_r &= \min\{C,\max\{G,G\lceil u_r/G\rceil\}\},\\
\mathcal{V}_r &= [b_r,b_r+V_r).
\end{aligned}
\end{equation}
The runtime shifts the attention mask to the same origin;
mixed-loop batches or incompatible layouts retain the
general KV view.
The loop-local view avoids exposing masked entries from
earlier banks to the attention kernel.

When prefill requires only next-token logits, the output
head projects only the last row of the final chunk in the
final loop.
During decoding, rows requiring logits are packed at the
front of the batch, allowing the head to process a prefix.
Together, these mechanisms reduce graph reconstruction
overhead and redundant memory allocation while avoiding
unnecessary computation during prefill and decoding.

\subsection{Bandwidth-Paced KV Pruning}
\label{sec:gpu}

\begin{figure*}[t]
  \centering
  \includegraphics[width=\textwidth]{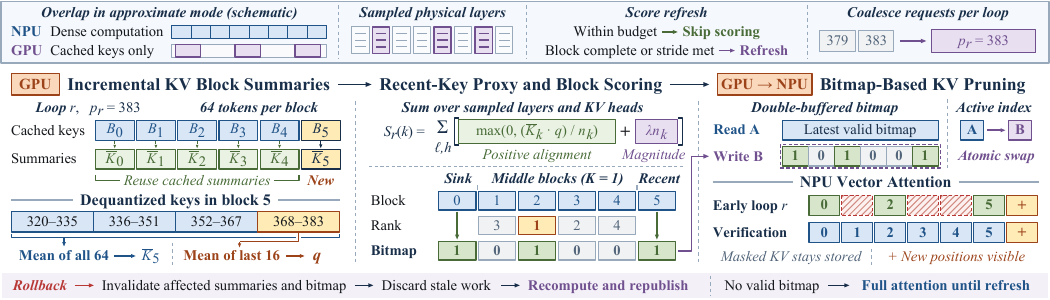}
  \caption{Bandwidth-paced KV pruning.}
  \label{fig:design-gpu}
\vspace{-4mm}
\end{figure*}

As shown in Section~\ref{sec:bandwidth}, long contexts
increase loop-specific KV traffic, while concurrent GPU
accesses can interfere with NPU decoding.
Figure~\ref{fig:design-gpu} illustrates how \LoopSystem{}
uses the GPU to score historical KV blocks asynchronously,
pruning less relevant blocks in early loops in approximate
mode.

\paragraph{Bandwidth-Paced GPU Processing.}
\LoopSystem{} keeps dense model computation on the NPU and
offloads KV block summarization and scoring to the GPU.
The GPU reads cached keys without accessing model weights.
To limit its memory traffic, the worker samples a subset of
physical layers, reuses block summaries, and refreshes
scores at a configured stride or on relevant KV changes.
These controls reduce GPU accesses while allowing KV
processing to overlap with NPU execution.

\paragraph{Incremental KV Block Summarization.}
For each early loop $r$ selected for pruning, the runtime
partitions cached positions into blocks $B_k$ of
$G_{\mathrm{kv}}=64$ consecutive tokens.
During small-batch decoding, it reports $p_r$ as one position
before the largest cached position in loop $r$.
For a contiguous cached history, the worker can process
$\lfloor(p_r+1)/G_{\mathrm{kv}}\rfloor$ completed blocks.
For each newly completed block $B_k$, sampled physical layer
$\ell\in\mathcal{L}$, and KV head $h$, the GPU computes
\begin{equation}
\label{eq:kv-block-summary}
\bar K_{\ell kh}^{(r)} =
\frac{1}{G_{\mathrm{kv}}}\sum_{p\in B_k}
\operatorname{Dequant}(K_{\ell ph}^{(r)}),
\end{equation}
where $K_{\ell ph}^{(r)}$ is the cached key at position $p$.
The worker retains these summaries for subsequent scoring.

When the history fits the retention budget, scoring
is skipped.
Otherwise, scores are refreshed when a block completes or
$p_r$ advances by the configured stride.
Pending valid requests are coalesced per loop at the
furthest reported position.
If a rollback invalidates or replaces cached keys, the
runtime marks affected block summaries and the loop's
bitmap stale.
It discards pending requests and results based on old
KV states and schedules a refresh.
The worker recomputes affected summaries for completed
blocks and refreshes the bitmap using the valid KV history.
Until a valid bitmap is ready, the decoder uses full-context
attention for that loop.

\paragraph{Recent-Key Proxy and Block Scoring.}
To score blocks without waiting for the current NPU query,
the GPU constructs a proxy from recent cached keys in the
same loop.
For each sampled layer and KV head, it averages up to
$w_r=\min(16,p_r+1)$ recent keys:
\begin{equation}
\label{eq:kv-query-proxy}
q_{\ell h}^{(r)}=\frac{1}{w_r}
\sum_{p=p_r-w_r+1}^{p_r}
\operatorname{Dequant}(K_{\ell ph}^{(r)}).
\end{equation}
Omitting loop superscript for clarity, let
$n_{\ell kh}=(\|\bar K_{\ell kh}\|_2^2+\epsilon)^{1/2}$,
where $\epsilon>0$.
The score of block $k$ in loop $r$ is
\begin{equation}
\label{eq:kv-block-score}
S_r(k)=\sum_{\ell\in\mathcal{L},h}
\left[
\max\left(0,\frac{\langle\bar K_{\ell kh},q_{\ell h}\rangle}
{n_{\ell kh}}\right)+\lambda n_{\ell kh}
\right].
\end{equation}
The first term measures only positive alignment with recent
keys, while the second favors blocks with high-magnitude
summaries; $\lambda$ balances their contributions.

\paragraph{Bitmap-Based KV Pruning.}
For each scored loop, the worker retains the initial sink
block and a recent local window $\mathcal{W}_r$ of blocks.
It also selects the top-$K$ blocks from the remaining middle
blocks $\mathcal{M}_r$, forming the retention set
\begin{equation}
\label{eq:kv-retention-set}
\mathcal{B}_r=\{0\}\cup\mathcal{W}_r\cup
\operatorname{TopK}_{k\in\mathcal{M}_r}S_r(k).
\end{equation}
The worker writes the resulting bitmap to an inactive
buffer and atomically publishes its index when ready.
Double buffering lets the decoder use the latest completed
bitmap during updates.
The decoder keeps newly appended positions visible and falls
back to full attention if no valid bitmap is available.

For selected loops, a zero bit masks its KV block,
allowing the NPU vector attention kernel to skip it.
Alternative branches in loop~1 reuse the bitmap with their
causal masks.
KV entries remain stored, and deeper verification loops
retain full-context attention.
Because pruning can change early-loop hidden states, full
attention in later loops does not guarantee serial greedy
equivalence.
The GPU worker is enabled only in approximate mode and can
be disabled while draft admission and graph management
remain active.
\section{Implementation}
\label{sec:implementation}

We implement \LoopSystem{} in 4,200 lines of C++ on top of
\texttt{llama.cpp}~\cite{llamacpp}, using its Hexagon HTP
and OpenCL backends without modifying model weights or
proprietary DSP kernels.
At load time, it reads physical layer counts, vocabulary
sizes, and KV dimensions from model metadata to support Ouro
and OrbitLM without model-specific tuning.

The CPU tracks ready rows in position order and updates
admission counters using verification feedback.
Suffix copying searches up to 16 trailing tokens; its copy
budget $L_s$ starts at 4 and is capped at 6.
Alternative branch admission uses $\tau_0=1.15$ and permits
up to three live alternatives.
For $B<4$, the cooldown is 48 updates at a $0\%$ promotion
rate and 32 updates at a nonzero rate below $15\%$; for
$B\geq4$, it is 40 updates below $25\%$.
The runtime maintains a 12-slot graph pool with a shared
workspace for decode batches of up to 16 rows.
It aligns KV banks to 64 slots and reserves a 64-slot tail
in the first bank for alternative-branch states.
For prefill, it uses 512-token chunks and enables
loop-local KV views for batches of at least 16 tokens, with
256-slot padding.
In approximate mode, the worker dynamically loads OpenCL
with a CPU fallback; a zero middle-block budget disables it.
By default, it samples eight evenly spaced physical layers
and refreshes scores every 12 positions or when a block
completes, using $\lambda=0.10$ and $\epsilon=10^{-6}$.
For GPU execution, it stages \texttt{Q8\_0} keys from each
completed 64-token block and retains FP16 summaries on the
GPU.
Partial sorting and bitmap publication run outside the NPU
submission thread without transferring weights.
On rollback, the runtime invalidates affected summaries and
bitmaps and discards stale work; the worker refreshes them
using valid KV states.
Until a valid bitmap is available, the affected loop uses
full attention.
The NPU vector attention kernel skips fully masked blocks.
\section{Evaluation}
\label{sec:evaluation}

\subsection{Experimental Setup}
\label{sec:setup}

\begin{table}[t]
  \centering
  \small
  \caption{Smartphone hardware configurations.}
  \label{tab:platforms}
  \begin{tabular*}{\columnwidth}
    {@{\extracolsep{\fill}}lcc@{}}
    \toprule
    \textbf{Component} & \textbf{OnePlus 15} & \textbf{OnePlus 13} \\
    \midrule
    SoC  & SM8850          & SM8750          \\
    CPU  & Oryon 4.61\,GHz & Oryon 4.32\,GHz \\
    GPU  & Adreno 840      & Adreno 830      \\
    NPU  & Hexagon v81     & Hexagon v79     \\
    DRAM & 16\,GB          & 24\,GB          \\
    \bottomrule
  \end{tabular*}
\end{table}

\paragraph{Hardware.}
We evaluate \LoopSystem{} on two commercial smartphones:
OnePlus~15 with Snapdragon 8 Elite Gen~5 and OnePlus~13
with Snapdragon 8 Elite.
Table~\ref{tab:platforms} summarizes their hardware
configurations.
The devices span two Snapdragon generations with different
compute capabilities and DRAM capacities.
We use the same runtime configuration and scheduling
parameters on both devices to assess \LoopSystem{}'s
portability across the two platforms.

\paragraph{Models.}
We evaluate \LoopSystem{} on three \LoopLMs{}: Ouro-1.4B,
OrbitLM-1.8B-Thinking~\cite{marchenko2026orbitlm}, and
Ouro-2.6B~\cite{zhu2025scaling}.
Table~\ref{tab:models} compares their parameter counts,
computational depths, and vocabulary sizes.
All models execute four loops with \texttt{Q8\_0} weights.
NPU execution uses \texttt{Q8\_0} KV caches, whereas the
OpenCL GPU baseline uses FP16 KV caches.

\paragraph{Datasets.}
We evaluate \LoopSystem{} on four LLM benchmarks covering
different tasks and context lengths.
GSM8K~\cite{cobbe2021gsm8k} evaluates mathematical reasoning,
MBPP~\cite{austin2021mbpp} covers code generation,
CNN/\allowbreak DailyMail~\cite{nallapati2016cnn} targets
news summarization, and LongBench~\cite{bai2024longbench}
covers long-context question answering and retrieval.
For LongBench, the evaluated prompts contain 2K--3K tokens.
These benchmarks vary in input length and generation
patterns, exposing \LoopSystem{} to different speculative
execution and KV access demands.

\paragraph{Baselines.}
We compare \LoopSystem{} against six on-device
inference baselines.
\textbf{GPU} and \textbf{CPU} perform standard
autoregressive decoding using the OpenCL and CPU
backends of \texttt{llama.cpp}, respectively.
\textbf{Serial-NPU} sequentially executes all
$R$ loops for each token on the NPU.
\textbf{SelfSpec-NPU} performs self-speculative
decoding by first drafting tokens using the initial
loop and then verifying them through full-depth
execution.
\textbf{LoopTransX}~\cite{park2026looptransx}
exploits retrieval-based drafting and adaptive
computation deferral to batch tokens at the same
loop depth.
\textbf{LOON}~\cite{dong2026loon} accelerates
cross-loop self-speculative decoding through
batched projections, loop-aware KV management,
and early draft verification.
We reimplement LoopTransX and LOON on the Hexagon
backend of \texttt{llama.cpp} following their
respective designs.
All baselines use the same weight quantization
as \LoopSystem{}.

\begin{table}[t]
  \centering
  \small
  \setlength{\tabcolsep}{3pt}
  \caption{Looped language model configurations.}
  \label{tab:models}
  \begin{tabular*}{\columnwidth}
    {@{\extracolsep{\fill}}lccc@{}}
    \toprule
    \textbf{Attribute} & \textbf{Ouro-1.4B}
      & \textbf{OrbitLM-1.8B} & \textbf{Ouro-2.6B} \\
    \midrule
    Model size      & 1.5\,GB & 1.9\,GB & 2.7\,GB \\
    Physical layers & 24      & 24      & 48      \\
    Loop count      & 4       & 4       & 4       \\
    Logical layers  & 96      & 96      & 192     \\
    Vocabulary size & 49,152  & 151,936 & 49,152  \\
    \bottomrule
  \end{tabular*}
\end{table}

\paragraph{Metrics.}
We use time per output token (TPOT) to measure decoding
performance.
We report time to first token (TTFT) and end-to-end
latency (E2E) to characterize prefill and inference
performance, respectively.
To characterize runtime overheads, we measure runtime
memory consumption, graph reuse rates, and graph
reallocation counts.

We evaluate \LoopSystem{} in two modes.
\textbf{\LoopSystem{}-Full} uses latency-guided draft
admission and shape-aware graph management while retaining
full-context attention.
\textbf{\LoopSystem{}-Sparse} additionally enables
bandwidth-paced KV pruning for long-context inference.
We verify \LoopSystem{}-Full's lossless decoding by
comparing its greedy outputs with those of Serial-NPU
on tested inputs.
For \LoopSystem{}-Sparse, we assess generation quality
using LongBench F1 scores.

\subsection{Overall Performance}
\label{sec:overall}

\begin{figure*}[t]
  \centering
  \includegraphics[width=\textwidth]{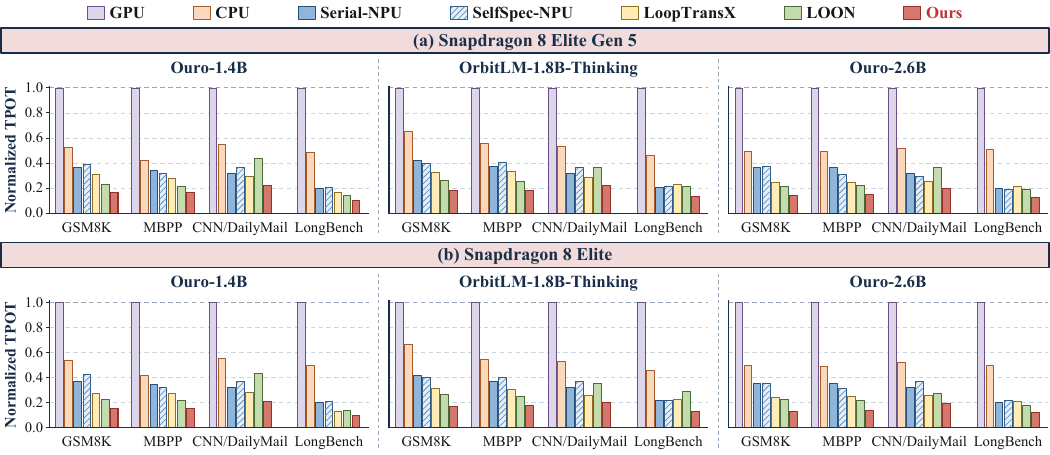}
\caption{Normalized decoding TPOT.}
  \label{fig:eval-tpot}
\vspace{-4mm}
\end{figure*}

\begin{figure}[t]
  \centering
\includegraphics[width=\columnwidth]{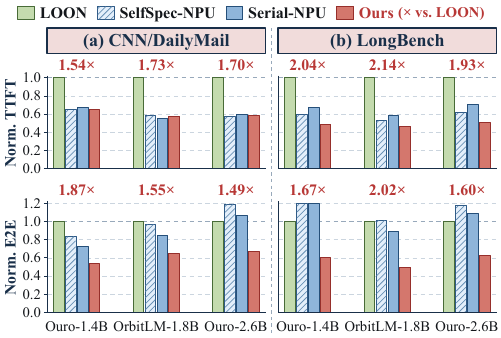}  \caption{Normalized TTFT (top) and end-to-end latency.}
  \label{fig:eval-ttft-e2e}
\vspace{-4mm}
\end{figure}

\paragraph{Decoding Performance.}
Figure~\ref{fig:eval-tpot} compares decoding TPOT,
normalized to the OpenCL GPU baseline, across three
models and four benchmarks on both smartphones.
\LoopSystem{} achieves the lowest TPOT across all evaluated
configurations.
On GSM8K, MBPP, and CNN/DailyMail, \LoopSystem{}-Full
achieves geometric-mean decoding speedups of $5.78\times$,
$3.03\times$, $2.03\times$, and $2.09\times$ over GPU, CPU,
Serial-NPU, and SelfSpec-NPU, respectively, across models
and platforms.
Its greedy outputs match those of Serial-NPU on the tested
inputs.

Among the two mobile inference systems, LOON achieves lower
TPOT than LoopTransX on GSM8K and MBPP, whereas LoopTransX
performs better on CNN/DailyMail.
Compared with LoopTransX and LOON, respectively,
\LoopSystem{}-Full achieves geometric-mean speedups of
$1.61\times$ and $1.57\times$, with corresponding peak
speedups of $1.88\times$ and $2.04\times$.
On LongBench, \LoopSystem{}-Sparse achieves geometric-mean
decoding speedups of $1.63\times$ over LoopTransX and
$1.57\times$ over LOON across the models and platforms.
For example, on GSM8K and Snapdragon 8 Elite Gen~5,
\LoopSystem{}-Full reaches 24.80, 22.69, and
14.70\,tokens/s on Ouro-1.4B, OrbitLM-1.8B-Thinking, and
Ouro-2.6B, respectively.

\paragraph{Prefill Performance.}
Figure~\ref{fig:eval-ttft-e2e} compares TTFT across
NPU-based inference systems on CNN/DailyMail and LongBench
on Snapdragon 8 Elite Gen~5.
Across the three models, \LoopSystem{}-Full achieves
$1.54\times$--$1.73\times$ TTFT speedups over LOON on
CNN/DailyMail, while \LoopSystem{}-Sparse achieves
$1.93\times$--$2.14\times$ on LongBench.
The larger gains on LongBench are consistent with
loop-local KV views reducing scans of masked entries in
other loops as prompt length grows.

\paragraph{End-to-End Performance.}
On CNN/DailyMail, \LoopSystem{}-Full achieves
$1.49\times$--$1.87\times$ end-to-end speedups over LOON
across all models.
Although Serial-NPU and SelfSpec-NPU have comparable or
slightly lower TTFT in some configurations,
\LoopSystem{}-Full achieves lower end-to-end latency and
faster decoding.
On LongBench, \LoopSystem{}-Sparse achieves
$1.60\times$--$2.02\times$ end-to-end speedups over LOON
with loop-local prefill and bandwidth-paced KV pruning.

\subsection{Performance Breakdown}
\label{sec:breakdown}

We examine decoding latency, runtime buffer allocation,
and CPU scheduling and GPU scoring times on selected
LongBench samples across all models on Snapdragon
8 Elite Gen~5.

\begin{figure*}[t]
  \centering
  \includegraphics[width=\textwidth]{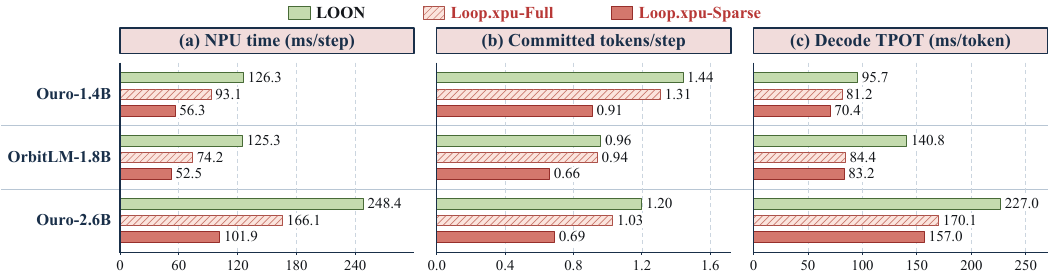}
  \caption{Decoding performance breakdown on LongBench.}
  \label{fig:eval-latency}
\vspace{-4mm}
\end{figure*}

\paragraph{Latency Breakdown.}
Figure~\ref{fig:eval-latency} compares NPU execution
latency per decoding step, committed tokens per step, and
TPOT for LOON and the two \LoopSystem{} modes.
LOON commits more tokens per step than both modes, but
incurs higher NPU execution latency across all three models.

Compared with LOON, \LoopSystem{}-Full reduces NPU execution
latency per step by 26.3\%--40.8\%, while committing
2.1\%--14.2\% fewer tokens per step.
Despite the lower committed-token rate, its measured TPOT
is 15.2\%--40.1\% lower.

\LoopSystem{}-Sparse further reduces NPU execution latency
per step by 29.2\%--39.5\% compared with
\LoopSystem{}-Full, but also commits fewer tokens per step.
For OrbitLM-1.8B-Thinking, NPU execution latency decreases
from 74.2 to 52.5\,ms per step, while committed tokens per
step decrease from 0.94 to 0.66.
The corresponding TPOT decreases from 84.4 to
83.2\,ms/token, a reduction of 1.4\%.
These results show that lower per-step NPU latency does not
necessarily lead to a proportional reduction in TPOT.

\begin{figure}[t]
  \centering
  \includegraphics[width=\columnwidth]{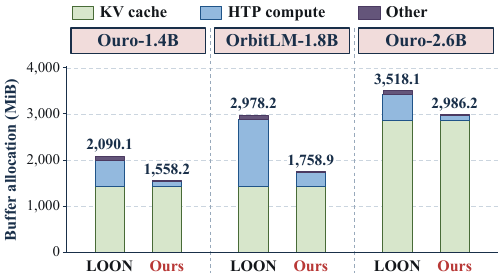}
  \caption{Runtime buffer allocation on LongBench.}
  \label{fig:eval-memory}
\vspace{-4mm}
\end{figure}

\paragraph{Memory Footprint.}
Figure~\ref{fig:eval-memory} compares KV cache, HTP compute
workspace, and other runtime buffer allocations against LOON.
\LoopSystem{}-Full and \LoopSystem{}-Sparse have identical
allocations in these three categories and share the same bar
in the figure.

With shared workspaces and chunked prefill, \LoopSystem{}
reduces HTP compute workspace by 78.8\%--80.9\% compared
with LOON.
The largest absolute reduction occurs on
OrbitLM-1.8B-Thinking, where the workspace decreases from
1,458.0 to 308.8\,MiB.
Alternative branches also reuse existing KV banks, avoiding
a dedicated branch bank.

Across the reported buffer categories, \LoopSystem{} reduces
allocation by 531.9--1,219.3\,MiB (15.1\%--40.9\%)
compared with LOON.
Both Ouro models save 531.9\,MiB, but Ouro-2.6B has a smaller
relative reduction because of its larger KV cache.
After optimization, KV caches account for 81.2\%--95.6\%
of the reported runtime buffer allocation.

\paragraph{Heterogeneous Execution Overhead.}
Across the three models, CPU scheduling takes
33.6--57.5\,ms per request, accounting for 0.12\%--0.37\%
of end-to-end latency.
Each GPU scoring operation takes 5.95--7.28\,ms, with
277.8--694.7\,ms of cumulative GPU execution per request.

Scoring runs asynchronously, so the decoder uses the latest
valid bitmap without waiting for the next update.
If no valid bitmap is available, the affected loop uses
full attention.
GPU scoring can overlap with NPU execution, while concurrent
accesses continue to share DRAM bandwidth.

\subsection{Ablation Study}
\label{sec:ablation}

We evaluate eight configurations ($A_0$--$A_7$) across
five LongBench tasks per model on Snapdragon 8 Elite Gen~5,
using a context capacity of 3,584 tokens.
Starting from LOON ($A_0$), these configurations evaluate
latency-guided draft admission ($A_3$--$A_5$),
shape-aware graph management ($A_0$--$A_3$), and
bandwidth-paced KV pruning ($A_5$--$A_7$).

\subsubsection{Latency-Guided Draft Admission}

\begin{figure}[t]
  \centering
  \includegraphics[width=\columnwidth]{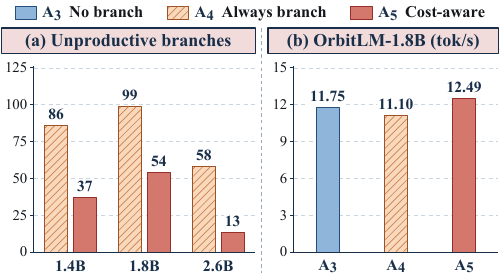}
  \caption{Impact of alternative branch admission.}
  \label{fig:eval-admission}
\vspace{-4mm}
\end{figure}

We evaluate alternative branch admission while keeping
graph management and KV organization unchanged.
We compare execution without alternative branches ($A_3$),
unconditional branching ($A_4$), and latency-guided
admission ($A_5$).
As shown in Figure~\ref{fig:eval-admission}(a), $A_5$
reduces unproductive branches by 45.5\%--77.6\% relative
to $A_4$ across the three models.

For OrbitLM-1.8B-Thinking, unconditional branching reduces
decoding throughput by 5.5\%, from 11.75 to
11.10\,tokens/s, as shown in Figure~\ref{fig:eval-admission}(b).
Latency-guided admission reduces unproductive branches from
99 to 54 and raises throughput to 12.49\,tokens/s.
This improves throughput by 12.5\% over unconditional
branching and by 6.3\% over execution without alternative
branches.

\begin{figure*}[t]
  \centering
  \includegraphics[width=\textwidth]{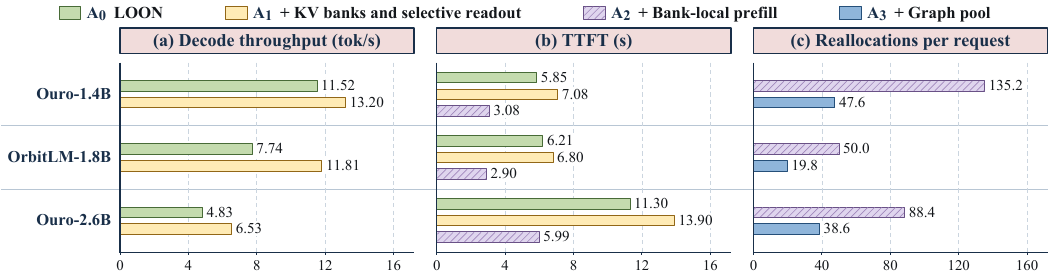}
  \caption{Ablation of shape-aware graph management.}
  \label{fig:eval-ablation-runtime}
\vspace{-4mm}
\end{figure*}

\subsubsection{Shape-Aware Graph Management}

Adding per-loop KV banks and selective readout ($A_1$)
increases decoding throughput by 14.6\%--52.6\% over
LOON ($A_0$), but also increases TTFT by 9.5\%--23.0\%,
as shown in Figure~\ref{fig:eval-ablation-runtime}(a)--(b).
The largest throughput gain occurs on
OrbitLM-1.8B-Thinking, where throughput rises from 7.74
to 11.81\,tokens/s.

Because $A_1$ retains a global KV view, the attention
kernel scans masked entries in earlier banks during prefill.
For Ouro-2.6B, TTFT increases from 11.30\,s under $A_0$
to 13.90\,s under $A_1$.
Applying loop-local KV views ($A_2$) reduces it to 5.99\,s.
Across the three models, $A_2$ reduces TTFT by
56.5\%--57.4\% relative to $A_1$ and by 47.0\%--53.3\%
relative to LOON.

Adding the 12-slot graph pool ($A_3$) allows recurring
execution graphs to share a workspace.
Compared with $A_2$, $A_3$ reduces graph reallocations
per request by 56.3\%--64.8\% and improves decoding
throughput by 3.6\%--5.9\%, as shown in
Figure~\ref{fig:eval-ablation-runtime}(c).
The measured ION allocation does not increase because
the cached graphs share temporary buffers.

\subsubsection{Bandwidth-Paced KV Pruning}

Compared with $A_5$, recency-only pruning reduces draft
acceptance by 10.6--20.0 percentage points across the three
models.
For OrbitLM-1.8B-Thinking, acceptance falls from 92.0\%
to 72.0\%, potentially adding decoding steps, while
end-to-end latency increases from 9.19 to 9.35\,s despite
reduced KV accesses.

GPU-assisted KV block selection ($A_7$) skips
73.0\%--78.7\% of middle-context blocks across the three
models.
For OrbitLM-1.8B-Thinking, it reduces end-to-end latency
to 8.27\,s, a reduction of 10.0\% relative to $A_5$ and
11.6\% relative to $A_6$.

\begin{figure}[t]
  \centering
  \includegraphics[width=\columnwidth]{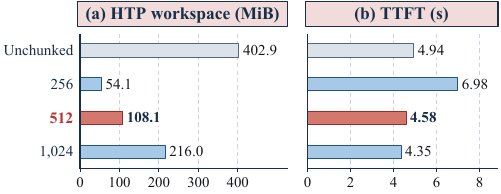}
  \caption{Prefill chunk size, workspace, and TTFT.}
  \label{fig:eval-chunk}
\vspace{-4mm}
\end{figure}

Compared with recency-only pruning, $A_7$ improves
LongBench F1 from 16.15 to 23.53 on Ouro-1.4B and from
37.21 to 38.26 on OrbitLM-1.8B-Thinking.
Both scores also exceed their full-context $A_5$ results.
On Ouro-2.6B, however, $A_7$ reduces F1 by 2.02 points
relative to $A_5$.
These results show that the quality impact of KV pruning
depends on the model.

\subsection{Sensitivity Analysis}
\label{sec:sensitivity}

We evaluate the sensitivity of \LoopSystem{} to graph pool
capacity, prefill chunk size, KV block budget, and sparse
loop selection on Snapdragon 8 Elite Gen~5.

\paragraph{Graph Pool Capacity.}
We vary the graph pool capacity $M$ and measure graph
rebuilds and workspace allocation.
Increasing $M$ from 1 to 12 reduces the graph rebuild rate
from 60.2\% to 0\% on OrbitLM-1.8B-Thinking and from
66.3\% to 10.8\% on Ouro-2.6B
(Figure~\ref{fig:motiv-memory}(a)).
For Ouro-2.6B, $M=16$ eliminates rebuilds
in the evaluated trace.
Across the evaluated pool sizes, the shared workspace
remains 39.83\,MiB for OrbitLM-1.8B-Thinking and
14.73\,MiB for Ouro-2.6B.

\paragraph{Prefill Chunk Size.}
We vary the prefill chunk size for Ouro-2.6B on LongBench
with a context capacity of 3,584 tokens
(Figure~\ref{fig:eval-chunk}).
Without chunking, prefill uses 402.9\,MiB of HTP workspace
and 82.1\,MiB of host buffers, with a TTFT of 4.94\,s.
Using 256-token chunks reduces HTP workspace by 86.6\%
to 54.1\,MiB, but increases TTFT by 41.3\% to 6.98\,s.
The default 512-token chunks reduce HTP workspace by 73.2\%
to 108.1\,MiB and host buffers to 22.1\,MiB, while reducing
TTFT by 7.3\% to 4.58\,s.
Increasing the chunk size to 1,024 tokens nearly doubles
HTP workspace to 216.0\,MiB, but reduces TTFT by only
0.23\,s to 4.35\,s.

\begin{figure}[t]
  \centering
  \includegraphics[width=\columnwidth]{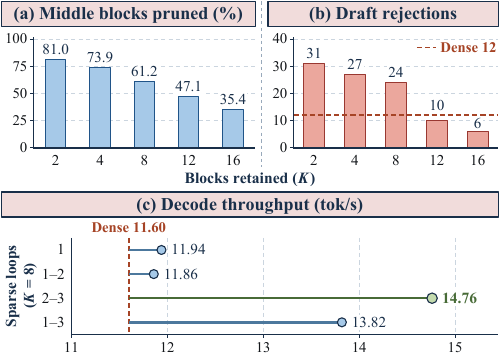}
  \caption{Sensitivity to KV pruning on Ouro-1.4B.}
  \vspace{-5mm}
  \label{fig:eval-sparse}
\end{figure}

\paragraph{KV Block Budget.}
We vary the number $K$ of retained middle KV blocks in
loops~1--2 on Ouro-1.4B.
For $K\in\{2,4,8\}$, pruning skips 61.2\%--81.0\% of
middle blocks, but draft rejections increase to 24--31
from 12 under full-context attention
(Figure~\ref{fig:eval-sparse}(a)--(b)).
Generating 96 tokens requires 156--175 decoding steps,
compared with 115 under full-context attention.
For $K\in\{12,16\}$, draft rejections fall to 6--10 and
decoding takes 109--117 steps.
Although these configurations prune fewer blocks, they
achieve 14.74--14.84\,tokens/s, a 27.1\%--27.9\% improvement
over full-context execution.

\paragraph{Sparse Loop Selection.}
We fix $K=8$ and vary the loops using sparse attention
(Figure~\ref{fig:eval-sparse}(c)).
Moving pruning from loops~1--2 to loops~2--3 preserves
full-context attention in both the drafting and final
verification loops.
Draft rejections fall from 24 to 14, and decoding steps
fall from 156 to 97.
Throughput increases from 11.86 to 14.76\,tokens/s,
a gain of 24.5\% over pruning loops~1--2 and 27.2\%
over full-context execution.
Extending pruning to loop~1 raises rejections to 21 and
reduces throughput to 13.82\,tokens/s.
\section{Related Work}
\label{sec:related-work}

\paragraph{Looped Language Models and Self-Speculation.}
Universal Transformers introduce recurrent weight sharing
to increase computational depth without proportionally
increasing parameters~\cite{dehghani2019universal}.
Recent \LoopLMs{} repeatedly execute shared Transformer
blocks to improve reasoning at a fixed parameter
budget~\cite{zhu2025scaling,geiping2025scaling}.
Dual-Slot reorganizes recurrent computation into parallel
latent and prediction slots~\cite{hao2026dualslot}.

To accelerate decoding, WaveFront batches tokens at
different loop depths to overlap drafting and
verification~\cite{ha2026wavefront}.
CopyLoop extends draft paths with continuations following
matched context suffixes and filters them through shallow
checks~\cite{du2026copyloop}.
LoopAhead uses a lightweight lookahead drafter and
intermediate feedback to guide
speculation~\cite{liu2026loopahead}.

\paragraph{Mobile LoopLM Inference.}
LOON optimizes shared projection execution, per-loop KV
access, and early draft checking on mobile
NPUs~\cite{dong2026loon}.
LoopTransX combines retrieved drafts, loop-aligned execution,
and cost-aware scheduling~\cite{park2026looptransx}.
For cross-loop batches, \LoopSystem{} adapts copied
continuations and alternative branches using verification
feedback and profiled NPU latency at different batch sizes.
It also shares workspaces across cached execution graphs
and reuses speculative KV states.

\paragraph{Long-Context KV Management.}
QUEST uses the current query to select KV pages for
attention, reducing memory traffic~\cite{tang2024quest}.
For \LoopLMs{}, LoopCache cyclically shares KV accesses
across loops during speculation and recomputes verification
using correct loop-specific histories~\cite{fu2026loopcache}.
\LoopSystem{} uses recent keys as a query proxy to score
KV blocks asynchronously on the GPU with paced updates.
Its approximate mode prunes early-loop KV accesses while
retaining full-context attention in deeper verification
loops.

\paragraph{Mobile LLM Inference.}
Prior mobile systems address memory and compute constraints
through weight offloading, quantization, and heterogeneous
execution~\cite{xue2024powerinfer2,li2026bigmomo,zou2026mixmomo}.
Other work maps dynamic KV reuse across requests onto static
NPU graphs~\cite{huang2026dynamic}.
\LoopSystem{} targets \LoopLMs{} whose weights can reside
in DRAM, focusing on dynamic speculation and per-loop KV
access across mobile processors.
\section{Conclusion}
\label{sec:conclusion}

Cross-loop \LoopSSD{} exposes parallelism in \LoopLMs{},
but speculative overhead and limited mobile memory and
bandwidth can offset its latency benefits.
We present \LoopSystem{}, which adapts draft admission to
NPU latency, shares graph workspaces and branch KV prefixes,
and applies bandwidth-paced KV pruning in approximate mode.
Across three models and two Snapdragon smartphones,
\LoopSystem{}-Full achieves up to $2.04\times$ lossless
greedy decoding speedup over LOON.

\bibliographystyle{ACM-Reference-Format}
\ifLoopHasReferences
  \bibliography{references}
\fi

\end{document}